\documentclass[]{fairmeta}

\title{Objective vs. Subjective Content Understanding: Quantifying the Gap Between World Knowledge in Foundation Models And User Behavior For Short-Video Engagement Forecast}

\author[1]{Hao Yu}
\author[1]{Yuanfeng Li}
\author[1]{Zhenheng Yang}
\author[1]{Yang Gao}
\author[1]{Chenghui Yu}
\author[1]{Robert Jing}
\author[1]{Matt Neal}
\author[1]{\\Jianyu Wang}
\author[1]{Rui Luo}
\author[1]{Jagadish Ramamurthy}
\author[1]{Hongyu Xiong}
\author[1]{Xiangjun Fan}
\author[1]{\\Yang Song}
\author[1]{Lars Backstrom}
\author[1]{Fei Sha}

\affiliation[1]{Meta}

\abstract{
Foundation models encode objective, largely static world knowledge, formalized in language and, increasingly, in pixels and other modalities. But how well do they capture the knowledge embedded in user behavior — signals that are noisy, context-dependent, and irreducibly subjective? Much of modern recommendation implicitly assumes the two coincide: cold-start leans on multi-modal embedding similarity, and generative retrieval derives semantic IDs from frozen multi-modal encoders. We make this assumption explicit and measure its cost.

Using large-scale short-video data, we quantify the gap between objective content understanding (frozen foundation model embeddings) and subjective content understanding (models tuned end-to-end to interaction data) through two tasks. First, we predict a content item's lifetime engagement rates along a graded ladder of subjective signal — a learned head over frozen embeddings versus end-to-end fine-tuning. End-to-end adaptation wins consistently, by 13–20\% relative $R^2$ over the strongest frozen embedding alternative; notably, the gap is largest for the smallest backbone and narrows as the encoder scales from 2B to 8B parameters, suggesting scale partially — but far from fully — substitutes for behavioral supervision. Second, we autoregressively forecast engagement-intensity trajectories over a content's first 24 hours to locate the crossover at which observed behavior renders content understanding uninformative. Objective knowledge carries real but narrow value: it is worth at most about one hour of early engagement traffic, after which observed behavior dominates.

Beyond quantifying practitioner folklore, we contribute strong machine learning models for engagement forecasting, and — via a stylized  analysis and a random-vs-production  — argue that the  gap is governed by the platform's distribution policy, making the alignment of semantic and behavioral similarity a central obstacle for foundation model powered recommenders.
}

\date{\today}
\correspondence{Yang Song and Fei Sha at \email{\{adamsong, feisha\}@meta.com}}

\usepackage{amsmath,amsfonts}
\usepackage{amsopn,bm,mathtools}

\usepackage{nicefrac}       

\newcommand{\ProbOpr}[1]{\mathbb{#1}}

\newcommand{\expect}[2]{%
\ifthenelse{\equal{#2}{}}{\ProbOpr{E}_{#1}}
{\ifthenelse{\equal{#1}{}}{\ProbOpr{E}\left[#2\right]}{\ProbOpr{E}_{#1}\left[#2\right]}}} 
\newcommand{\var}[2]{%
\ifthenelse{\equal{#2}{}}{\ProbOpr{VAR}_{#1}}
{\ifthenelse{\equal{#1}{}}{\ProbOpr{VAR}\left[#2\right]}{\ProbOpr{VAR}_{#1}\left[#2\right]}}} 

\usepackage{xspace}

\providecommand{\red}{}
\renewcommand{\red}[1]{\textcolor{red}{#1}}

\renewcommand{\include}[1]{\hfill\red{DO NOT USE \texttt{include}; USE \texttt{input} INSTEAD!!!}\hfill}

\newcommand{\eg}{\emph{e.g.}\xspace}
\newcommand{\ie}{\emph{i.e.}\xspace}

\newcommand{\dsRate}{LER-Prod}          
\newcommand{\dsTraj}{EIT-Prod}          

\newcommand{\cb}{\texttt{Crystal Ball}\xspace}
\newcommand{\cbno}{\texttt{Crystal Ball w/o content}\xspace}
\newcommand{\cbcont}[1]{\texttt{Crystal Ball w/ #1}\xspace}
\newcommand{\timesfm}{\texttt{TimesFM}\xspace}
\newcommand{\timesfmno}{\texttt{TimesFM(zero-shot)}\xspace}
\newcommand{\timesfmft}{\texttt{TimesFM(fine-tuned)}\xspace}
\newcommand{\timesfmhyper}{\texttt{Hyper-TimesFM}\xspace}
\newcommand{\timesfmcont}[1]{\texttt{Hyper-TimesFM w/ #1}\xspace}
\newcommand{\elasticshape}{\texttt{Growth Scaling}\xspace}

\usepackage[colorinlistoftodos,prependcaption,textsize=tiny]{todonotes}

\newcounter{fs}
\newcommand{\fs}[1]{%
\refstepcounter{fs}%
{%
\todo[color=orange, size=\footnotesize]{%
[\textbf{fs:\thefs}] #1}%
}}%
\renewcommand{\fs}[1]{}

\begin{document}

\maketitle

\section{Introduction}

Frontier models have shown remarkable capabilities in understanding multi-modal contents. They describe factually the contents, recognize object semantic categories and their specific instances (such as celebrities), perform OCRs, infer motions and predict future video frames, etc.  Those capabilities are acquired via training on vision-language datasets where objective and static world knowledge are transcribed predominantly in text tokens describing the correspondences between visual and other modalities. 

\emph{How well is this objective understanding aligned with how viewers interact with contents?} Take short-video recommendation systems such as YouTube Shorts, Instagram or TikTok as a concrete example. If such alignment exists,  the objective understanding would be very informative in recommending contents to its users. To some degree, this alignment seems to exist especially where the (textual) descriptions are correlated with typical human reactions and feelings. For example, \texttt{a beautiful landscape scenery}  almost surely gives its viewers positive feelings and is likely more favored than \texttt{a dark alley}. But is a content being more likable consistently resulting in more thumb-ups,  shares or comments? 

How a viewer interacts with a content is necessarily \emph{subjective}, heavily context-dependent, and stochastically inconsistent. Recommendation system researchers have long known that the same content presented to a viewer at different times and places does not often elicit the same response from the viewer.  The \emph{subjectivity} is not limited to multi-modal contents. Subjective language understanding, such as appreciating sarcasm or humor, is ubiquitous~\citep{Song2025LargeLM}. To capture precisely a viewer's subjective understanding, the models need to have a theory of mind of the viewer and the complete context --- neither is feasible at present time.  

Thus, we distinguish objective content understanding from \emph{\textbf{subjective content understanding}}.  Subjective content understanding is not explicitly derived from a content's intrinsic modality -- pixels, sounds, or texts. Rather, it is implied in the interactions between viewers and contents and is not factoid based. 
Given the insufficient alignment between the objective knowledge and subjective content understanding,  it would be naive to assume that those frontier models have enough knowledge to infer in high accuracy about the subjective effects of contents on viewers.  Yet, in many works in recommendation systems, this lack of perfect alignment is assumed to be negligible or remediable.  For example, the problem of content cold start -- to recommend a new content with little interaction with viewers --  is commonly addressed with a strategy heavily leveraging \emph{objective} semantic similarity between cold and warm items. Similarly, in generative retrieval, semantic ID, popularly used to tokenize contents, derives primarily from multi-modal embeddings generated by  multi-modal foundation models~\citep{rajput2023recommender,deng2025onerec}. 

In this work, we clarify this assumed position.  We study how to quantify the gap between those two types of knowledge. Specifically, we investigate from the angle of measuring their predictive powers on recommendation related tasks:
\begin{itemize}
\item How big is the discrepancy between the two types of knowledge in forecasting viewers' interaction with contents?
\item How to quantify precisely the value of objective content understanding, measured in the cost of collecting subjective interaction data?
\end{itemize}
We address them by a set of experiments. We design two predictive tasks to treat the knowledge in frozen multi-modal models as objective content understanding and the knowledge in end-to-end tuned multi-modal models with respect to interaction data as knowledge of subjective understanding. We  compare those models' predictive performance. We remark that  the implication  of those questions has been noted in prior research and have been identified with conventional wisdom. Our goal is to quantify them, in a rigorously constructed scope, to complement the folklore or the ``rule of thumb''. For instance, in some generative retrieval system, aligning semantic manifolds and user behavior manifolds is an important step to derive semantic IDs to represent tokens~\citep{deng2025onerec}.

A large body of literature also exists analyzing the gap between frozen multi-modal models and fine-tuned ones, reviewed in \S~\ref{sRelated}.  We treat their findings as a premise and investigate the aforementioned research questions in carefully constructed predictive modeling tasks, resulting in precise quantification, while industry-scale recommendation systems have many interdependent components.

Our contributions are as follows.  We gain insights and quantify the differences between objective and subjective content understandings through two benchmark tasks for predicting content engagement potentials. First, objective world knowledge lags behind subjective content understanding in capturing viewer behavior. Second, while providing a coarse estimate during the ``cold start'' phase, objective knowledge's value diminishes quickly when the behavior data are utilized. In one particular task (and platform), we show that the time elapse is at most 1-hour.  Besides quantifying those notions, we make technical contributions by presenting strong statistical methods in modeling (trajectories of) content engagements, which are challenging problems in their own rights. 

The rest of the paper is organized as follows. We describe the main idea in \S~\ref{sMain}, followed by the detailed experimental design and the corresponding machine learning methods in \S~\ref{sTasks} and \S~\ref{sMethods} respectively.  Experimental results are reported in \S~\ref{sResults}. Related works are described in \S~\ref{sRelated} and we discuss and conclude in \S~\ref{sDiscuss}.

\section{Main Idea}
\label{sMain}

We ground our investigation on two predictive tasks which are relevant to recommendation systems. The central theme  is to estimate a content's engagement potential, such as the number of likes, shares, or the amount of watch times.  To build a machine learning model for that purpose, we need to represent a content. We study how objective and subjective understanding differ in representing the content and affecting predictive performance.

To represent a content with objective knowledge, we use its embedding generated from an off-the-shelf multi-modal model with frozen weights. To incorporate subjective understanding into representing a content, we unfreeze the multi-modal model and  fine-tune them with respect to the interaction data. 

Fine-tuning is a standard practice. Compared to a frozen model, we expect  fine-tuning brings gains in performance though it comes at a price: both training and inference take resources as one has to deploy multiple models which are tuned  with respect to different downstream tasks. In contrast, adapting a frozen (thus shareable) model's embedding output with a (lightweight) adaptation module is more convenient and economical. But this convenience and reduction in cost come with a price: models using objective knowledge consistently lags  behind models with subjective content understanding in terms of predictive performance.

Our aim is not to re-establish the conventional wisdom that these two types of knowledge differ empirically. Instead, we quantify it. It is difficult, however,  to pinpoint the origin and exactly how subjective content understanding affects modeling. A full theoretical account is beyond this work. Nonetheless, in what follows, we offer several \emph{intuitive insights} by focusing on a stylized setup. 

Consider a content $v$ and a set of viewers $u$. Let $\textsf{emb}(v)$ and $\textsf{emb}(u)$ be  the \emph{ground-truth} embeddings for $v$ and $u$ respectively.  In recommendation systems, a \emph{normative theory} for the engagement likelihood is to use \ the inner product between the pair, referred as ``two-tower modeling''~\citep{covington2016deep}. The average engagement potential $e_v$ of the content is thus given \emph{approximately} by
\begin{align}
e_v \approx \int \langle \textsf{emb}(v), \textsf{emb}(u) \rangle \pi(u| v) du & =\langle \textsf{emb}(v), \mathbb{E}_{u\sim \pi} \textsf{emb}(u) \rangle\\
& = \langle \textsf{emb}(v), f_\pi(v) \rangle  \label{eAvgViewEmbedding}
\end{align}
where $\pi()$ is the content distribution policy $p(u | v)$ and $f_\pi(v)$ denotes the expectation of the viewer embedding. Due to the dependency on the  conditional distribution, $f_\pi(v)$ is a necessarily a function of $v$.

Suppose we estimate $e_v$ with a machine learning model $g(h(v))$ where $h(v)$ is the embedding from a foundation model and $g(\cdot)$ is a regressor, sometimes referred as ``prediction head''.  If we use the ``objective'' $h(v)$ to approximate $\textsf{emb}(v)$, then the model incurs an error caused by the misalignment between the content embedding and the expected viewer embedding $f_\pi(v)$ under the platform's \emph{distribution policy}. Since an off-the-shelf and frozen frontier model does not have access to the distribution policy, the error, \ie the difference between $g(h(v))$  and the observed engagement potential, \ie, a noisy version of $e_v$ would be large.

On the other end,  a fine-tuned model with subjective content understanding extracted from interaction data would have learned to align with the expected viewer embedding --- in this aspect, the subjective content understanding contains knowledge about the platform's distribution policy, thus reducing the error.

The key is the dependency on the distribution policy. While each individual viewer's interaction with a content is highly subjective, the \emph{aggregated} subjectivity across viewers is shaped by the platform's distribution policy.  This is in contrast to the special case of  the \emph{unlikely} thus hypothetic setting where the policy is random distribution $\pi_0 = \pi(u|v) \propto 1 $:
\begin{equation}
    e_v^{\textsf{rand}} \approx \langle \textsf{emb}(v),  \overline{\textsf{emb}(u)} \rangle =\langle \textsf{emb}(v), f_0 \rangle
\end{equation}
where $f_0$ denotes $\overline{\textsf{emb}(u)}$, the averaged viewer embedding which is now \emph{independent} of both the platform and the content.   

Noting the difference between $f_\pi(v)$ and $f_0$, we conjecture that a predictive model that is trained on the random distribution policy shall perform significantly worse than a model that is trained on a non-random distribution policy for production system, if both are evaluated on the production data. 
We revisit this point in \S~\ref{sDiscuss}, where our preliminary studies confirms this intuition, cf. Table~\ref{tCross}.

Thus, our insight is that \textbf{subjective content understanding takes the strongest effect when the production policy is significantly different from the random distribution}. 
Hence, the more specialized  the content distribution policy, the harder for a frozen foundation model to rely on objective content understanding to infer the interaction between viewers and contents. This work provides the first empirical evidence in \S~\ref{sDiscuss}.



\section{Tasks}
\label{sTasks}

Both predictive tasks are to estimate the engagement potentials at the content level. We use item and content interchangeably.

\subsection{Lifetime Engagement Rate (LER)}

A content's lifetime engagement rate is its aggregated reception at asymptote. It is given by
\begin{equation}
    \textsf{engagement rate} = \frac{\textsf{\# of engagement events}}{\textsf{\# of views}}
\end{equation}
We are interested in the following engagement events: likes (thumb-ups), shares, saves, video completions, follows, video watch percentage as a quotient similar to rate, and profile visits.  Formally, the task is to predict a vector of $S$ engagement rates
$y_i \in [0,1]^{S}$ from an item $i$ via
\begin{equation}
\hat{y}_i = h_\theta \big(\phi(x_i)) \in [0,1]^{S},
\label{eq:task1}
\end{equation}
where $\phi(x_i)$ is the content embedding, and $h_\theta$ a prediction head. $\phi$ can be frozen
(using objective content understanding to predict) or fine-tuned jointly with $h_\theta$ (end-to-end, using subjective content understanding signals to predict).

\begin{figure}[t]
\centering
\includegraphics[width=0.9\columnwidth]{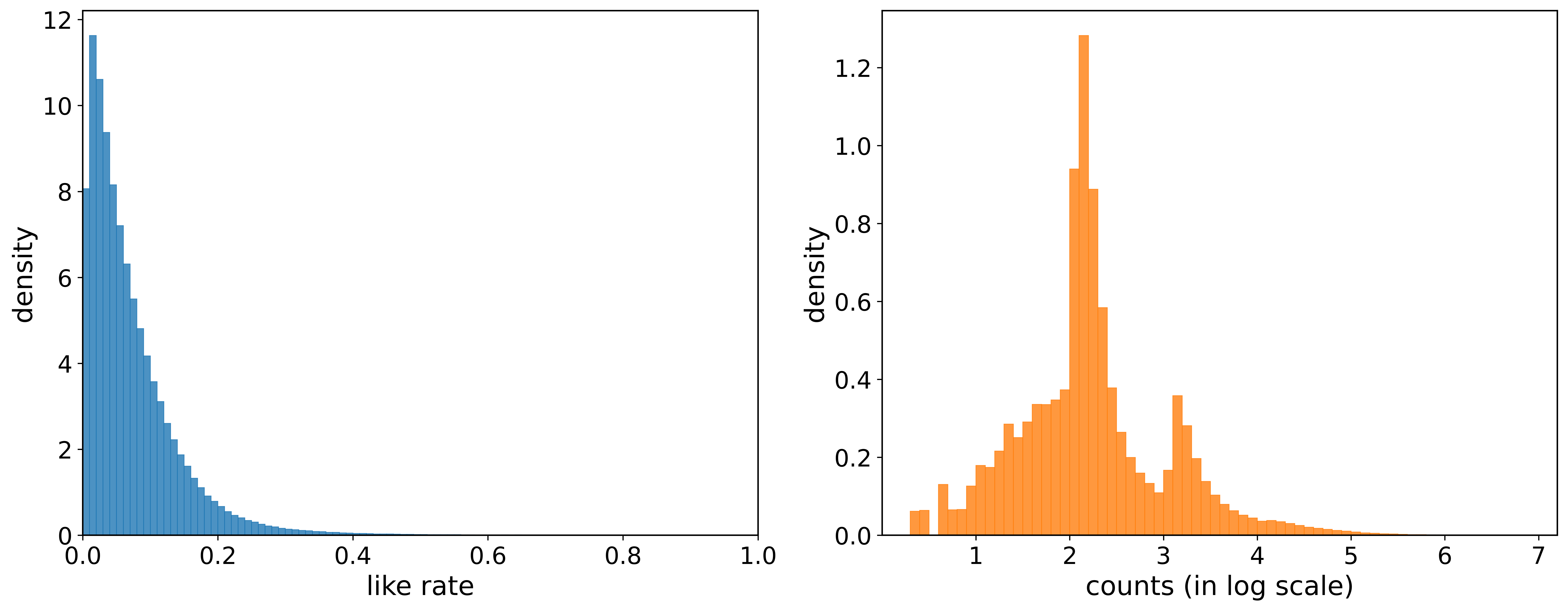}
\caption{Engagement rates (Left) and engagement counts (Right) are heavily skewed.}
\label{fSkewed}
\end{figure}

While similar tasks exist, LER is especially challenging given the heavily skewed targets --  Fig.~\ref{fSkewed} plots the distribution of like rate on the data we have used.  Most contents do not reach a significantly higher rate above population average, with a few popular contents (``breakouts'') achieve very high engagement rates. Moreover, a large body of contents has near-zero engagement rates.

\subsection{Engagement Intensity Trajectory (EIT)}

We constructed the EIT task to measure the amount of interaction data that is needed so that objective content understanding is no longer informative. The goal is to predict auto-regressively the trajectories of engagement intensity with respect to time, using both content embedding and observed interaction data up to the prediction time.  We then probe at what time point, direct observations of subjective understanding dominate objective understanding. (Note that it is impossible to predict accurately the \emph{whole trajectory} without using subjective content understanding data and relying on only objective content understanding.) 

\begin{figure}[t]
\centering
\includegraphics[width=0.9\columnwidth]{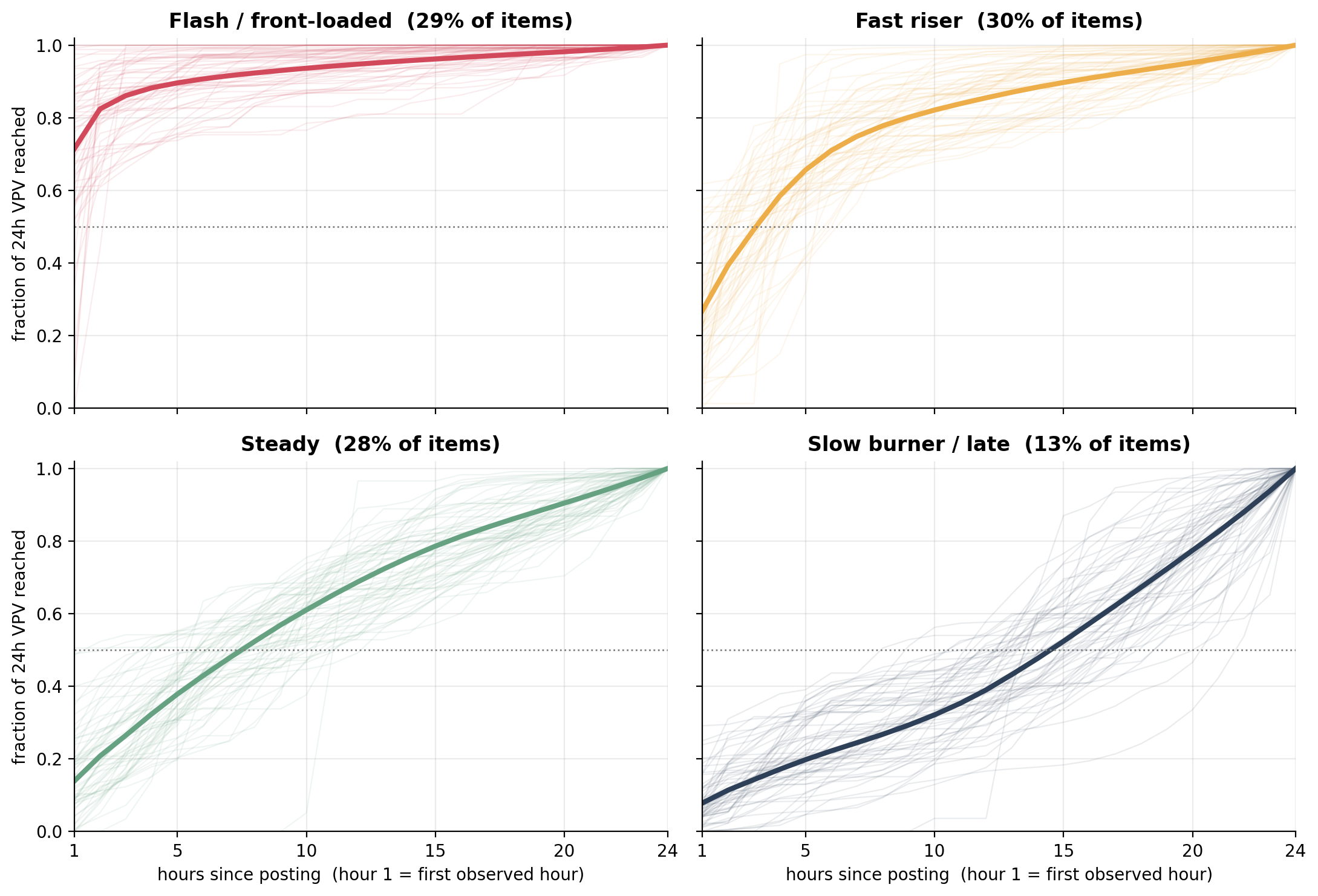}
\caption{Illustration of 4  dynamical patterns of engagement intensity at hourly resolution. Light curves are the trajectories of each item's  number of views, normalized to its 24-hour total (hour~1 = first observed hour). The thicker lines are the average across the items:  \emph{flash} ($29\%$; most views arrive in the first hour), \emph{fast risers} ($30\%$; half by hour~3), \emph{steady} ($28\%$; roughly linear), and \emph{slow burners} ($13\%$; half only by hour~15). Data are from a short-video proprietary platform.}
\label{fTrajType}
\end{figure}

Specifically, we forecast the early trajectory of
engagement events. Each item is described by cumulative counts $c_{i,s,t}$ for $S$ engagement
signals (e.g., views, likes, shares) at hourly resolution over a horizon of $T$
hours, non-decreasing in $t$ by construction. We
pose the task autoregressively through an \emph{observation cutoff} $k$: hours
$t < k$ are treated as observed and the model must forecast the remaining hours
$t \ge k$. The cutoff $k=0$ is the content-only cold start, in which the model
has seen no engagement whatsoever and must rely entirely on content. Each
subsequent time $k$ hands the model one more hour of observed viewer interactions. Predictions and targets are expressed in $\log$ space, $y = \log(1+c)$, both because the counts are
heavy-tailed and because errors are naturally multiplicative at this scale.
Writing $y_{i,s,t} = \log(1+c_{i,s,t})$ for the $\log$-cumulative value, the
forecaster $F_\theta$ maps the (optional) content embedding $e_i = \phi(x_i)$
and the observed prefix to the future of the trajectory,
\begin{equation}
\hat{y}_{i,k,s,t} =
\Big[\,F_\theta\big(e_i,\; \{y_{i,s',t'}\}_{t' < k}\big)\Big]_{s,t},
\qquad t \ge k,
\label{eq:forecast}
\end{equation}
jointly for all signals $s$ and future hours $t \ge k$. The content
term is optional: dropping $e_i$ leaves a pure time-series forecaster over the
observed prefix (the content-blind lever), while whether $\phi$ is frozen or
fine-tuned defines an additional lever whether to use objective or subjective content understanding signals. Fig.~\ref{fTrajType} illustrates 4 typical dynamics of the number of views of contents in the dataset.

\section{Methods}
\label{sMethods}
We now sketch the machine learning models for each of the two tasks. Details are in Appendix~\ref{appModelTrainingDetails}.
\subsection{LER}

\paragraph{Content encoders} 

The objective representation of an item is a single vector $e_i = \phi(x_i)$
produced by a vision-language embedding model. The encoder ingests the item's
multi-modal content, a set of uniformly sampled video frames together with the
associated texts (title, body, OCR, and ASR transcripts), and returns an
embedding. We use state-of-the-art Qwen3-VL~\citep{bai2025qwen3vltechnicalreport} backbones, each a multi-modal LLM that
extracts the last-layer hidden state of its final token as the embedding.
We compare three backbones that span scale:
2B~\citep{li2026qwen3vlembeddingqwen3vlrerankerunifiedframework}, 4B~\citep{jiang2026embed}), and 8B~\citep{li2026qwen3vlembeddingqwen3vlrerankerunifiedframework}).

\paragraph{Prediction Head and Training Loss}
We model the engagement rates with an MLP head $h_\theta$ over the content embedding. When several rates are available, they can be predicted either jointly through a
single shared head or separately with per-rate heads. Throughout, $\tilde{y}=y^{p}$ denotes the (optionally)
power-transformed target, which compresses extreme values and reduces skewness of the heavy right-tailed distributions. 
The simplest head is the
\textbf{mean squared error (MSE)} head,
\begin{equation}
\mathcal{L}_{\mathrm{MSE}} =
\frac{1}{N}\sum_{i=1}^{N} \big\lVert \hat{y}_i - \tilde{y}_i \big\rVert_2^2 .
\label{eq:mse}
\end{equation}
Because engagement rates are bounded probabilities rather than unconstrained
reals, we also consider two \emph{distributional} heads that model the full
conditional distribution of each rate with a Beta law, whose support is exactly
$[0,1]$. Both emit per-signal concentrations $\alpha_{is},\beta_{is}>0$. The
\textbf{Beta-NLL} head minimizes the negative log-likelihood of the
interior-clipped target $\tilde{y}^{c}_{is}=\mathrm{clip}(\tilde{y}_{is},\epsilon,1-\epsilon)$,
\begin{equation}
\mathcal{L}_{\mathrm{NLL}} =
-\frac{1}{N}\sum_{i=1}^{N}\sum_{s=1}^{S}
\log p_{\mathrm{Beta}}\!\big(\tilde{y}^{c}_{is};\,\alpha_{is},\beta_{is}\big).
\label{eq:betanll}
\end{equation}
The \textbf{Beta-DSS} head reuses the same $(\alpha,\beta)$ but replaces the
likelihood with the Dawid--Sebastiani score on the Beta moments,
\begin{equation}
\begin{aligned}
\mathcal{L}_{\mathrm{DSS}} &=
\frac{1}{N}\sum_{i,s}\!\left[
\frac{(\tilde{y}^{c}_{is}-\mu_{is})^2}{\sigma_{is}^2+\epsilon}
+ \log\!\big(\sigma_{is}^2+\epsilon\big)\right], \\
\mu &= \tfrac{\alpha}{\alpha+\beta},\qquad
\sigma^2 = \tfrac{\alpha\beta}{(\alpha+\beta)^2(\alpha+\beta+1)}.
\end{aligned}
\label{eq:betadss}
\end{equation}
which trades some of the NLL's tail sensitivity for a smoother objective that we
find more robust in practice. A subtle but important detail is initialization: rather than let the
Beta heads open at the uninformative $\mu=0.5$, we initialize them by the
method of moments (setting the output bias through a numerically stable
inverse-softplus) so that at step zero they already predict the data's own mean
and spread, which materially speeds and stabilizes convergence on the
lower-mean rates.

\paragraph{Dataset Construction}
We construct an internal short-video dataset \textbf{\dsRate{}} for this task. The dataset is collected from a proprietary short-video platform: ~2,460,000 training items and a
fixed evaluation set of ~398,000 items, each labeled with the seven lifetime engagement rates, including like, share, save, video completed, follow, video watch percentage, and profile visit rate.  We also constructed another specialized dataset in similar vein, described in \S~\ref{sDiscuss}.

Additionally, we use the public
\textbf{SnapUGC}~\citep{li2024delving} benchmark to validate our findings. On this benchmark, our goal is to predict engagement continuation rate, the probability of watch time exceeding 5 seconds, which measures how well the video's outset retains viewers' interest.  We used  48,000 items of the original 106,000 due to expiry of the original videos.
We adopt a $90/10$ random split (43{,}581 / 4{,}776) and use four frames plus the title and
description, with no audio.  On this dataset, We report Spearman Rank Correlation Coefficient (SRCC), Pearson Linear Correlation Coefficient (PLCC) and Root Mean Square Error (RMSE) following the paper~\citep{li2024delving}.  

\paragraph{Baselines and model variants} \label{sec:rate_baselines}
We experiment 3 conditions:  without using objective content understanding (\emph{baseline}), 
\emph{adaptation} (a trained neural network head on the frozen
embedding) with 2 levels (\emph{shallow} where we use linear regressor and \emph{deep} where we use 3-layer neural networks) , and \emph{end-to-end} (LoRA fine-tuning of the underlying foundation models, jointly with the heads).
The baseline level uses no
content: a population mean, and a gradient-boosted tree over bucketed creator
metadata (\eg gender, follower count, location), which captures whatever signal is
available from who posted the item rather than from what it contains. 

\paragraph{Metrics}
We report the coefficient of determination $R^2$ and Spearman rank correlation
$\rho$ on \dsRate{}, and SRCC, PLCC, and RMSE on SnapUGC to match its published
protocol. All rate metrics are computed in the original space, with predictions clipped to
$[0,1]$.

\subsection{EIT}

\begin{figure}[t]
\centering
\includegraphics[width=0.8\textwidth]{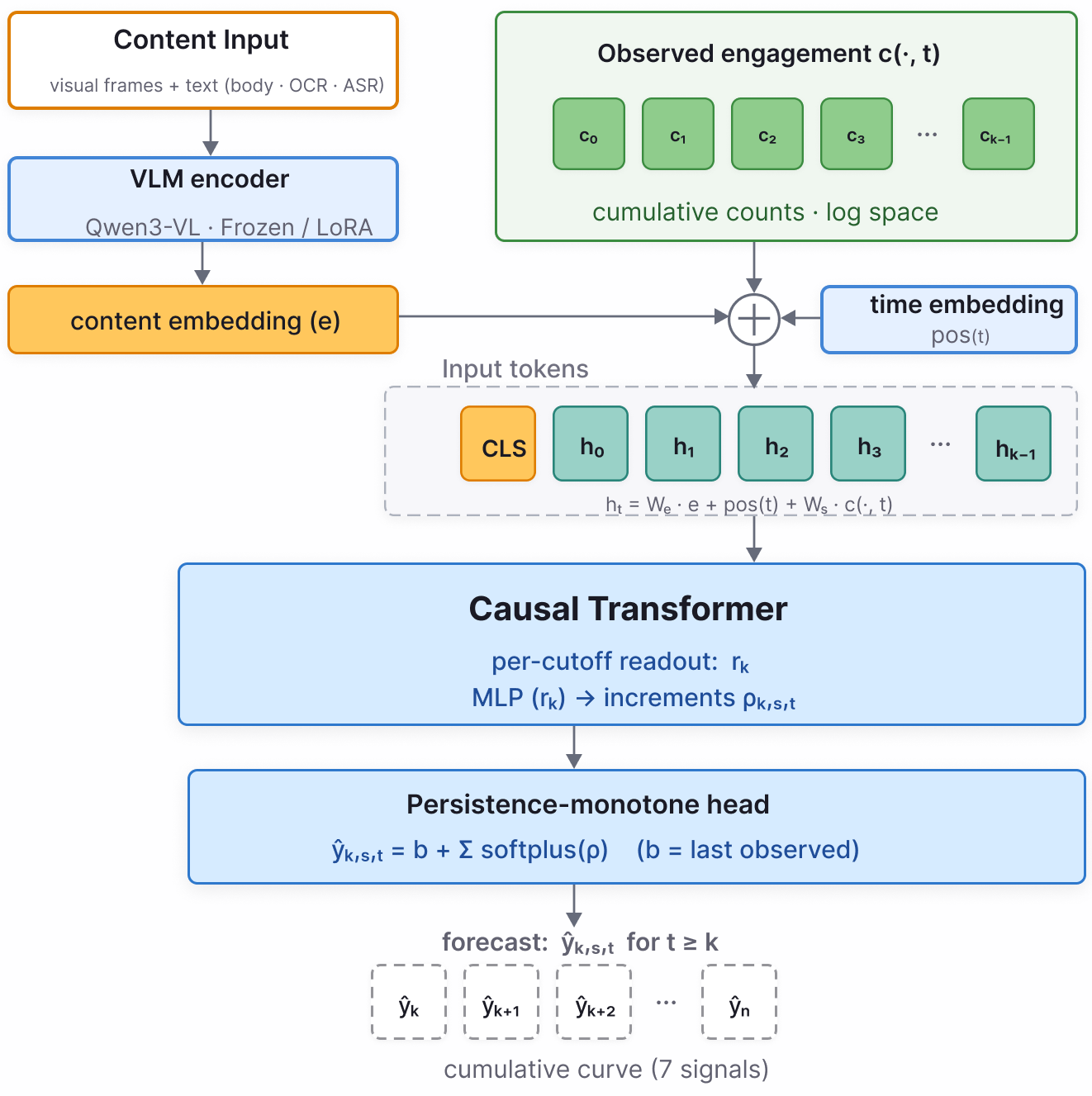}
\caption{Model architectural diagram of \cb. See texts for details.}
\label{fArch}
\end{figure}

\paragraph{Trajectory Models}

We design two families of content-conditioned trajectory forecaster: a causal
transformer augmented by content embeddings, referred to as \cb and a content-conditioned time series foundation model built on \timesfm~\citep{das2024decoder}.

\cb cast forecasting as a single causal-attention pass that emits every cutoff's prediction at once. Each observed hour $t$ is encoded as a soft token that sums a
learned projection of its signal values $\log(1+\{c_{st}\}_{s=1}^S)$, a learned positional embedding $p_t$, the
projected content embedding $e_i$, and a   
\texttt{[CLS]} token:
\begin{equation}
h_t = W_s\, c_{\cdot,t} + p_t + W_e\, e_i, \qquad
h_{\texttt{cls}} = u + W_e\, e_i,
\label{eq:tokens}
\end{equation}
where $W_s$ and $W_e$ are learned projections and $u$ the content-modulated  \texttt{[CLS]} token. See Fig.~\ref{fArch} for the model architecture.

A single self-attention pass over the sequence $[\texttt{[CLS]}, h_0, \dots, h_{k-1}]$ under a causal (triangular) mask  yields, at a cutoff position $k$, a readout that has attended only to the \texttt{[CLS]} and hours $0,\dots,k-1$ without seeing th efuture, that is, precisely cutoff $k$'s observed prefix. One forward pass thus produces the readouts for all $K$ cutoffs at once. Let $r_{i,k}$ denote the position-$k$ readout. An MLP maps it to raw per-hour, per-signal increments $\rho_{i,k,s,t} = [\mathrm{MLP}(r_{i,k})]_{s,t}$, which are aggregated into a monotone trajectory. Taking the last observed value as the anchor $b_{i,k,s} = y_{i,s,k-1}$ (with $b_{i,0,s}=0$),
\begin{equation}
\hat{y}_{i,k,s,t} =
b_{i,k,s} + \sum_{t'=k}^{t} \texttt{softplus} \big(\rho_{i,k,s,t'}\big),
\qquad t \ge k .
\label{eq:monotone}
\end{equation}
Because the non-negative \texttt{softplus} accumulate on top of the last observation, the forecast  is monotone in $t$ by construction, exactly matching the cumulative structure of the target and eliminating an entire class of physically impossible (non-monotone or below-anchor) predictions.

To isolate the effect of the sequence encoder from that of the content representation, we include an RNN variant that keeps the above setup unchanged and uses a one-pass GRU as the encoder. 

We have also applied  \timesfm and its variants to our time series modeling~\citep{das2024decoder}. \timesfm is a large time-series foundation model pretrained on a broad corpus of real-world time series and state-of-the-art for time-series forecasting. \timesfm accept only trajectories of predicted variables as inputs and does not accept content embeddings. Thus, besides applying zero-shot \timesfm and \timesfm fine-tuned on our interaction data, we also devise a hypernet \timesfm to incorporate content information. 

Specifically, a hypernetwork turns the content embedding into a per-item low-rank (LoRA) update of the host's self-attention projections. The embedding is first compressed to a content code $z_i = W_z\, e_i$ and passed through a shared trunk $u_i = \texttt{GELU}(W_u\, z_i)$. Every adapted projection $\ell$ (the query, key, value, and output maps of \emph{each} decoder layer  carries a learned target embedding $\tau_\ell$, and two \emph{shared} generators $g_A, g_B$ emit its rank-$r$ factors, which additively update the frozen weight $W^{(\ell)}_0 \in \mathbb{R}^{d_{\mathrm{out}} \times d_{\mathrm{in}}}$:

\begin{align}
A^{(\ell)}_i &= g_A\big([u_i;\, \tau_\ell]\big), \\
B^{(\ell)}_i &= g_B\big([u_i;\, \tau_\ell]\big), \\
W^{(\ell)}_i & = W^{(\ell)}_0 + s\, B^{(\ell)}_i A^{(\ell)}_i,
\end{align}
with $A^{(\ell)}_i \in \mathbb{R}^{r \times d_{\mathrm{in}}}$, $B^{(\ell)}_i \in \mathbb{R}^{d_{\mathrm{out}} \times r}$, $r \ll \min(d_{\mathrm{in}}, d_{\mathrm{out}})$, and a fixed scale $s$. Sharing $g_A, g_B$ across all projections and specializing them only through $\tau_\ell$ keeps the hypernetwork compact, and $B^{(\ell)}_i$ is zero-initialized so that \timesfmhyper starts exactly from the pretrained host \timesfm. Only the hypernetwork ($W_z, W_u, g_A, g_B, \{\tau_\ell\}$) is trained, while every host weight
$W^{(\ell)}_0$ stays frozen.

For \timesfmhyper to produce content-based prediction at cutoff $k=0$ where there is no interaction data,  we attach a small MLP
$g_\zeta$ that maps the content embedding $g_\zeta(e_i) \in \mathbb{R}^{S}$ as the context for time $k=0$ then  apply the same hypernet-modulated host to generate the whole engagement intensity trajectory. (For all other \timesfm without content information, we use the population mean to predict the whole trajectory starting $k=0$.) 

\paragraph{Training objective} We train models with an
absolute-error criterion, applied per cutoff over future cells only.
Defining the per-signal, per-cutoff mean error as
\begin{equation}
\ell_{s,k} =
\frac{\sum_{i}\sum_{t \ge k} \lvert \hat{y}_{i,k,s,t} - y_{i,s,t}\rvert}
     {\sum_{i}\sum_{t \ge k} 1},
\label{eq:ellsk}
\end{equation}
the training objective is
\begin{equation}
\mathcal{L}_{\mathrm{traj}} =
\frac{1}{S}\sum_{s=1}^{S}\frac{1}{Z_s}
\left(\frac{1}{K}\sum_{k=0}^{K-1}\ell_{s,k}\right),
\label{eq:trajloss}
\end{equation}
where the inner average over $k$ implements \emph{equal-cutoff weighting} (each averaged error $\ell_{s,k}$ at the  cutoff $k$ contributes equally), and $Z_s$ is a per-signal normalizer set to the signal's log-target variance, which places the signals on a
common scale so that the high-variance view count does not swamp the rest.

\paragraph{Dataset Construction}
We collect \textbf{\dsTraj{}}, a trajectory dataset from a proprietary
short-video platform, recording each item's seven engagement-signal counts
(video views, likes, shares, comments, reports, watch-time, and skips) at hourly
resolution from creation through the first 24 hours of consumption. It comprises
5.20M training items, a held-out evaluation set of 315{,}648 items, and a 1.03M
``online'' set drawn from a later time window that we use only for the
continue-training ablation. (Note that this dataset is different from \textbf{\dsRate{}}.)

\paragraph{Baselines}
We compare against models that never
see content and predict from the observed trajectory alone. The primary content-blind reference is the aforementioned \timesfm~\citep{das2024decoder}, which we run both zero-shot and after full
fine-tuning on our training set. In either case it forecasts the trajectory from
the observed engagement prefix alone. We further include other baselines:
a mean-trajectory prior, persistence (holding the last observed value flat), and \elasticshape that scales the last observed value by the globally normalized trajectory shape. Concretely,
let $\bar{S}_s(t) \in [0,1]$ be the average fraction of the final count reached by hour $t$ for signal $s$, estimated on the training set. \elasticshape rescales the last observed value by this shared prior,
\begin{equation}
\hat{c}_{i,s,t} = c_{i,s,k-1}\,\frac{\bar{S}_s(t)}{\bar{S}_s(k-1)}, \qquad t \ge k,
\label{eq:anchor}
\end{equation}
so each item is assumed to maintain the same growth rate as the previous cutoff time, relative to the global prior. At the cold start ($k=0$)
it reduces to the mean-trajectory prior. 

\paragraph{Metrics}
We evaluate trajectory quality with the mean absolute error (MAE), which
pools the absolute error uniformly over every future cell across all cutoffs,
signals, and items:
\begin{equation}
\texttt{MAE} =
\frac{\sum_{i,k,s,t\,:\,t \ge k} \lvert \hat{y}_{i,k,s,t} - y_{i,s,t} \rvert}
     {\sum_{i,k,s,t\,:\,t \ge k} 1}.
\label{eq:male}
\end{equation}
Besides the aggregated error in predicting raw counts, we also use a metric associated with the intended use of the forecasters, which is to identify potential  
\emph{breakout} items early. An item is labeled a breakout if its final
cumulative view count crosses a fixed threshold, flagging the rare, high-value content a platform would most want to surface. At each cutoff $k$ we rank all
items by their \emph{predicted} final view count and report the area under the
precision--recall curve (PR-AUC) of that ranking against the true label. 
\section{Results}
\label{sResults}
We present main results in this section, with additional ones in the Supplemental.
\subsection{Predicting Lifetime Engagement Rate }

Table~\ref{tLER} summarizes our main findings from the LER task on the dataset \textbf{\dsRate{}}. We observe that
\begin{itemize}
\item Using subjective content understanding significantly improves model predictive performance across all model sizes and training objectives, in both evaluation metrics.
\item When using objective content understanding, probabilistic approaches tend to perform better because of their abilities in dealing with skewed data distribution.  
\end{itemize}

The same observations hold on predicting other engagement metrics (Engagement Continuation Rate) on the public available benchmark dataset \textbf{SnapUGC}, see Table~\ref{tSnapugc}. 

It is not surprising that end-to-end training performs the best as it incorporates subjective content understanding knowledge much more effectively than adaptation. Nonetheless, due to the expense of end-to-end tuning for both training and serving, in real-world applications, adaptation remains as an acceptable compromise.

\begin{table}[t]
\centering
\caption{Lifetime Engagement Rate Prediction on \textbf{\dsRate{}}. Reporting
averaged $R^2$ and Spearman coefficients $\rho$ (higher is better). \textbf{Beta*} is the better of the two Beta objectives (Beta-NLL, Beta-DSS) per row. Bold denotes the best in each row.}
\label{tLER}
\begin{tabular}{@{}l cc@{}}
\toprule
\textbf{Model ($\downarrow$) / training loss ($\rightarrow$)} & \textbf{MSE} & \textbf{Beta*} \\
\midrule
\multicolumn{3}{@{}p{\linewidth}@{}}{\textit{Baseline (no content information)}} \\
\quad Population mean   & $0.000 / 0.000$ & --- \\
\quad Creator metadata & $0.048 / 0.220$ & --- \\
\midrule
\multicolumn{3}{@{}p{\linewidth}@{}}{\textit{Use objective content understanding only (frozen embedding w/ linear regression head)}} \\
\quad Qwen3-VL 2B  & $0.277 / 0.599$ & --- \\
\quad Embed-RL 4B  & $0.296 / 0.615$ & --- \\
\quad Qwen3-VL 8B  & $0.347 / 0.653$ & --- \\
\midrule
\multicolumn{3}{@{}p{\linewidth}@{}}{\textit{Use objective content understanding only (frozen embedding w/ task adaptation head)}} \\
\quad Qwen3-VL 2B  & $0.460 / 0.710$ & $\mathbf{0.466} / \mathbf{0.720}$ \\
\quad Embed-RL 4B  & $0.479 / 0.727$ & $\mathbf{0.484} / \mathbf{0.736}$ \\
\quad Qwen3-VL 8B  & $0.512 / 0.742$ & $\mathbf{0.514} / \mathbf{0.753}$ \\
\midrule
\multicolumn{3}{@{}p{\linewidth}@{}}{\textit{Use subjective content understanding (end-to-end LoRA fine-tuning)}} \\
\quad Qwen3-VL 2B  & $0.554 / \mathbf{0.783}$ & $\mathbf{0.559} / 0.781$ \\
\quad Embed-RL 4B  & $0.566 / 0.781$ & $\mathbf{0.571} / \mathbf{0.790}$ \\
\quad Qwen3-VL 8B  & $\mathbf{0.583} / 0.794$ & $0.577 / \mathbf{0.798}$ \\
\bottomrule
\end{tabular}
\end{table}

\begin{table}[t]
\centering
\small
\setlength{\tabcolsep}{3.5pt}
\caption{Engagement Continuation Rate Prediction on \textbf{SnapUGC}. Reported are Spearman coefficients ($\rho$, or SRCC) and Pearson coefficients ($R$, or PLCC) (both higher are better) and RMSE (lower is better). \textbf{Beta*} is the better of the two Beta objectives (Beta-NLL, Beta-DSS) per row.}
\label{tSnapugc}
\begin{tabular}{@{}l cc@{}}
\toprule
\textbf{Model ($\downarrow$) / training loss ($\rightarrow$)} & \textbf{MSE} & \textbf{Beta*} \\
\midrule
\multicolumn{3}{@{}p{\linewidth}@{}}{\textit{Published results from~\cite{li2024delving}, for reference only due to differences in eval set and audio availability.}} \\
\quad DOVER~\citep{wu2023exploring} (best VQA baseline) & $0.619 / 0.622 / 0.203$ & --- \\
\quad SnapUGC~\citep{li2024delving}   & $0.675 / 0.688 / 0.174$ & --- \\
\midrule
\multicolumn{3}{@{}p{\linewidth}@{}}{\textit{Baseline (no content information)}} \\
\quad Mean predictor            & $0.000 / 0.000 / 0.291$ & --- \\
\quad Title/desc length (OLS)    & $0.230 / 0.171 / 0.286$ & --- \\
\midrule
\multicolumn{3}{@{}p{\linewidth}@{}}{\textit{Use objective content understanding only (frozen embedding w/ linear regression head)}} \\
\quad Qwen3-VL 2B & $0.637 / 0.640 / 0.223$ & --- \\
\quad Embed-RL 4B & $0.614 / 0.617 / 0.229$ & --- \\
\quad Qwen3-VL 8B & $0.627 / 0.627 / 0.227$ & --- \\
\midrule
\multicolumn{3}{@{}p{\linewidth}@{}}{\textit{Use objective content understanding only (frozen embedding w/ task adaptation head)}} \\
\quad Qwen3-VL 2B  & $0.640 / 0.646 / 0.222$ & $\mathbf{0.653} / \mathbf{0.659} / \mathbf{0.219}$ \\
\quad Embed-RL 4B  & $0.631 / 0.635 / 0.225$ & $\mathbf{0.649} / \mathbf{0.654} / \mathbf{0.220}$ \\
\quad Qwen3-VL 8B  & $0.648 / 0.654 / 0.220$ & $\mathbf{0.666} / \mathbf{0.674} / \mathbf{0.215}$ \\
\midrule
\multicolumn{3}{@{}p{\linewidth}@{}}{\textit{Use subjective content understanding (end-to-end LoRA fine-tuning)}} \\
\quad Qwen3-VL 2B  & $\mathbf{0.692} / \mathbf{0.697} / \mathbf{0.210}$ & $0.686 / 0.686 / 0.213$ \\
\quad Embed-RL 4B  & $0.685 / 0.689 / 0.215$ & $\mathbf{0.691} / \mathbf{0.693} / \mathbf{0.210}$ \\
\quad Qwen3-VL 8B  & $\mathbf{0.705} / \mathbf{0.708} / 0.210$ & $0.704 / 0.706 / \mathbf{0.206}$ \\
\bottomrule
\end{tabular}
\end{table}

\subsection{Predicting Engagement Intensity Trajectory}

We examine how much objective content understanding is useful. We report the main result in Fig.~\ref{fTraj}, with additional details in Fig.~\ref{fBreakout} and Table~\ref{tTraj} in Appendix. Our findings are:
\begin{itemize}
\item Forecast errors are dominated by those in the first few hours of contents appearing on the platform. 
\item Contrasting \cbcont{frozen Qwen} and \cbcont{fine-tuned Qwen} to \cbno, content information helps to reduce errors in the initial start ($k=0$). Starting $k=1$, all variants perform similarly. There is  a marginal benefit of using fine-tuned Qwen.   The same observation holds for the \timesfm model family,  contrasting the two variants of \timesfm with contents (\timesfmcont{frozen Qwen} and \timesfmcont{fine-tuned Qwen}) to \timesfmft.
\item  The weaker forecasters (\timesfmno and \elasticshape) needs about 15-20 hours to match stronger models, due to the lack of content information.
\item \cb models outperform  all \timesfm foundational models for temporal sequence modeling over the whole range of cutoffs. The latter needs about 5 hours view interaction data to catch up with the former. 
In particular \cbno performs significantly better than \timesfmno, while neither uses  contents. 
\end{itemize}

We conclude \textbf{objective content understanding has a value equivalent to 1 hour of viewer interaction data, at best}. For a weaker model such as \timesfmhyper and \timesfmft, another 4 hours of view interaction data are needed to catch up with a stronger model from \cb family which use subjective content understanding signals much better.

\begin{figure}[t]
\centering
\includegraphics[width=0.75\columnwidth]{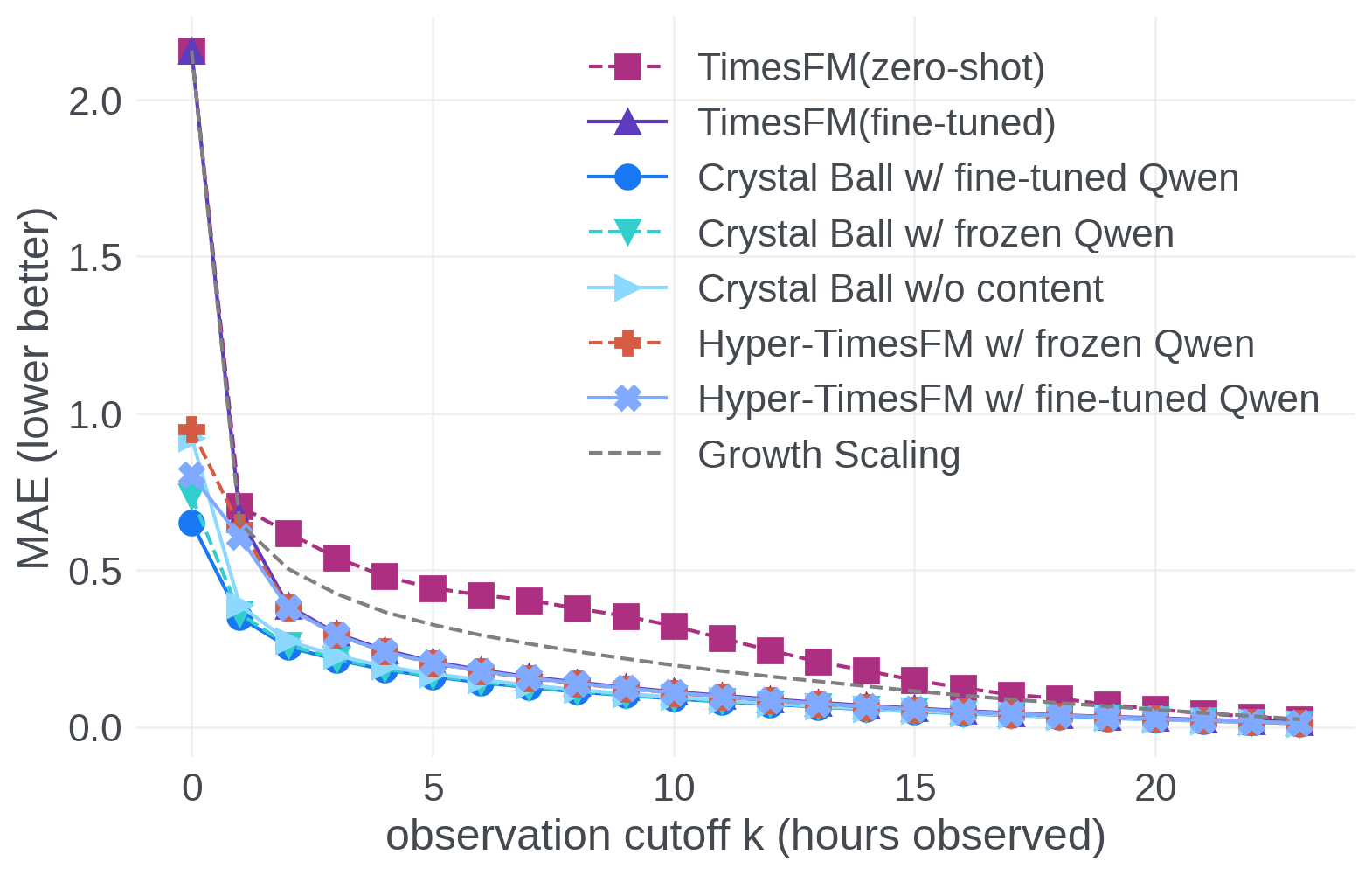}
\caption{MAE versus observation cutoff $k$ for the task EIT.}
\label{fTraj}
\end{figure}

\subsection{Further Analysis}

To gain further insight, we split forecast errors according to the 4 dynamics patterns shown in Fig.~\ref{fTrajType} and report results in Table~\ref{tDyn}. 

During cold-start phase, content signals help very little on the dynamics category Flash, demonstrating that subjective content understanding from view interaction data is essential. This is further confirmed by the large error reduction after 1-hour observation.  For other types of contents, content signals are helpful. However to reduce error more, longer observations are needed, especially for the slowest growth category. 


\begin{table}[t]
\centering
\setlength{\tabcolsep}{3pt}
\caption{Error breakdown in four trajectory dynamics for \cb models, with 95\% CIs. $\Delta_{\text{content}}=1-\texttt{w/}/\texttt{w/o}$;
$\Delta_{\text{obs}}=1-k{\ge}1(\texttt{w/})/k{=}0(\texttt{w/})$.}
\label{tDyn}
\begin{tabular}{@{}l ccc cc@{}}
\toprule
 & \multicolumn{3}{c}{Cold start ($k{=}0$)} & \multicolumn{2}{c@{}}{$k\ge1$} \\
\cmidrule(lr){2-4}\cmidrule(l){5-6}
Dynamics & \texttt{w/o} & \texttt{w/} & $\Delta_{\text{content}}$ & \texttt{w/} & $\Delta_{\text{obs}}$ \\
 & content & content \\
\midrule
Flash
 & $0.553$ & $0.531$ & $3.9\%$ & $0.062$ & $88.3\%$ \\
 & {\scriptsize$[0.549,0.557]$} & {\scriptsize$[0.528,0.534]$} & {\scriptsize$[3.2,4.7]$} & {\scriptsize$[0.062,0.062]$} & {\scriptsize$[88.3,88.4]$} \\
\addlinespace
Fast riser
 & $0.970$ & $0.672$ & $30.7\%$ & $0.125$ & $81.4\%$ \\
 & {\scriptsize$[0.963,0.977]$} & {\scriptsize$[0.668,0.676]$} & {\scriptsize$[30.3,31.1]$} & {\scriptsize$[0.124,0.125]$} & {\scriptsize$[81.3,81.5]$} \\
\addlinespace
Steady
 & $1.075$ & $0.755$ & $29.8\%$ & $0.188$ & $75.1\%$ \\
 & {\scriptsize$[1.067,1.083]$} & {\scriptsize$[0.750,0.760]$} & {\scriptsize$[29.4,30.1]$} & {\scriptsize$[0.188,0.189]$} & {\scriptsize$[74.9,75.2]$} \\
\addlinespace
Slow burner
 & $1.292$ & $0.886$ & $31.4\%$ & $0.321$ & $63.8\%$ \\
 & {\scriptsize$[1.278,1.306]$} & {\scriptsize$[0.878,0.895]$} & {\scriptsize$[31.0,31.8]$} & {\scriptsize$[0.319,0.324]$} & {\scriptsize$[63.4,64.1]$} \\
\bottomrule
\end{tabular}
\end{table}

\section{Related Work}
\label{sRelated}

Representing items (and users) is the core modeling challenge of recommendation systems. Classical approaches such as collaborative filtering represents each item by a learnable ID embedding trained purely from interaction data, which captures collaborative signal but generalizes poorly to unseen items. \citeauthor{yuan2023where} challenged  this long-standing paradigm and  show that, with a jointly trained (end-to-end) modality encoder, content-based recommenders (MoRec) can match or surpass ID-based ones even in the warm-start regime~\citep{yuan2023where}. However, the authors also pointed out the disadvantages: high compute cost for end-to-end training and whether the modality encoders in language and vision are flexible to support two-stage training, namely, extracting universal representations then training for recommendation system tasks, without end-to-end training. Their follow-up work further strengthen the gap between end-to-end training and frozen encoders in both language and vision modality~\citep{li2025exploring,cheng2024image}, effectiveness of adapting~\citep{fu2024exploring}.

Modern content-based generative recommender systems increasingly tokenize items into semantic IDs derived from frozen multimodal embeddings. TIGER introduced generative retrieval by decoding RQ-VAE semantic IDs autoregressively~\citep{rajput2023recommender}, and a growing body refines the tokenizer and architecture~\citep{ju2025generative}. The same reliance on objective semantic similarity underlies content cold-start, where new items are surfaced via embedding proximity to warm items. 

A recurring finding, echoing the discrepancy between ID-based representation and modality-based representation, however, is that raw foundation-model semantics are misaligned with recommendation objectives and must be reshaped toward behavioral semantics: alignment-based multimodal recommenders~\citep{liu2024alignrec} add explicit content–behavior alignment losses, and industrial generative recommenders such as OneRec report ablations showing that injecting co-engagement signal into the tokenizer's encoder training materially improves the semantic IDs~\citep{deng2025onerec}. 

In this work, we study short-video engagement prediction. Closest are works that predict short-video engagement directly from content. The SnapUGC benchmark~\citep{li2024delving} and the VQualA 2025 challenge~\citep{li2025vquala2025challengeengagement} have accelerated this area, with entries built on VQA-style quality models and large multimodal backbones~\citep{sun2025engagement}; a related strand argues LLMs/VLMs are strong zero-shot popularity predictors~\citep{kayal-etal-2025-large}, and temporal benchmarks emphasize that early engagement dominates late prediction~\citep{xu2025smtpdnewbenchmarktemporal}, a similar qualitative conclusion as ours though our data is hourly and we study both objective and subjective content understanding. Crucially, nearly all of these systems operate in the frozen-embedding or adaptation regime — extracting features from an off-the-shelf encoder and training a light head — rather than end-to-end tuning the encoder on interaction data.

This body of literature sets the background of our work: end-to-end fine-tuning is better than adaptation which is better than frozen features. Our contribution is orthogonal and quantitative.  We  quantify the cost of as well as the source of the misalignment they are correcting.  Instead of working on complex industry-scale  systems to measure recommendation effectiveness moving parts,  we focus on quantifying how large the residual gap is on noisy, multi-target engagement-rate regression at  scale. Additionally, no prior short-video work characterizes the temporal value of content: our EIT task localizes the crossover at which observed behavior renders content understanding uninformative — at most one hour on our platform — a measurement absent from the popularity-prediction literature.

\section{Discussion and Conclusion}
\label{sDiscuss}

Our experiments have shown that knowledge from subjective content understanding, when incorporated in ML models, significantly improves models relying solely on objective content understanding. While it is a common practice  to adapt objective content understanding with domain-specific data,  we have shown that the gap between objective and subjective content understanding is deep enough for adaptation to overcome effectively -- end-to-end fine-tuning is needed to maximize the quality. Moreover, in the second task of forecasting engagement trajectory, we have shown that content embeddings provides a similar value as  (at most) 1-hour of real viewer interaction data. This calls for a further careful analysis of the tradeoff between deploying expensive large frontier models and collecting viewer data with online traffic. 

While the results in Table~\ref{tLER} show that the gap between two types of knowledge persist despite scaling up the foundation models, we could hypothesize that an extremely large foundation model could understand \emph{all} viewer preferences and thus are able to reason with subjective content understanding knowledge on its own, without extracting from viewer and content interaction data. 

We probe this optimistic view by appealing to the stylized setup in \S~\ref{sMain}.  There, we have shown that the averaged engagement potential is determined by the alignment between the content embedding for the content $v$ and the averaged viewer embedding $f_\pi(v)$, cf. eq.~(\ref{eAvgViewEmbedding}).   We are cautious about  the hypothesis because the hypothesized foundation model would need to know how the product platform distributes contents to the viewers \emph{even if} the model is cognizant of each individual viewer's preference.  We thus conjecture that when evaluating on production data, a model fine-tuned on random distribution policy will significantly under-perform a model fine-tuned on the production distribution policy.

Table~\ref{tCross} tests this conjecture. We fine-tune two encoders end-to-end on the like rate - one on \texttt{random}-arm traffic and the other on \texttt{production}-arm traffic — and evaluate each on both targets. The diagonal (train/test on the same arm) is, as expected, strongest: 0.510 (\texttt{random}$\rightarrow$\texttt{random}) and 0.548 (\texttt{production}$\rightarrow$
\texttt{production}).

The informative quantity is the cross-model gap on a fixed evaluation target (the columns). On \texttt{production} test data, the \texttt{production}-trained model scores 0.548 while the \texttt{random}-trained model scores only 0.444 — a 18.9\% relative drop when the model was denied exposure to the production policy. On \texttt{random} test data, by contrast, the \texttt{random}-trained model (0.510) beats the \texttt{production}-trained model (0.483) by only 5.3\%. 



The asymmetry is telltale. A production policy trades off exploration and exploitation; its small exploratory (near-random) component lets a production-trained model recover most of the random-arm signal, hence the mild 5.3\% gap. The reverse does not hold: a random-trained model never sees the exploitation-shaped structure of production traffic, and pays 18.9\%. As discussed in \S~\ref{sMain}, the harder direction is the one requiring knowledge of $f_\pi(v)$
that a policy-agnostic (frozen, "objective") model cannot supply. This supports our intuition that how the objective–subjective gap widens: \emph{the more specialized the policy, the less an off-the-shelf model's objective understanding suffices}. We leave examining more engagement types and other experimental conditions to future work.

\begin{table}[t]
\centering
\caption{Evaluation ($R^2$) of models trained on subjective content understanding from source on target data. Cell subscripts are 95\% bootstrap CI half-widths.}
\label{tCross}
\begin{tabular}{cccc}
 target $\rightarrow$    & \texttt{random} &  \texttt{production } & cross-target\\
source$\downarrow$ & \texttt{arm} & \texttt{arm} & $\Delta$ \\ \hline
  \texttt{random arm}     & $0.510_{\pm.003}$ & $0.444_{\pm.003}$ & $12.9\%_{\pm0.8}$\\ \hline
  \texttt{production arm}  & $0.483_{\pm.003}$ & $0.548_{\pm.002}$ & $11.9\%_{\pm0.6}$\\\hline
  $ \text{cross-source}\ \Delta $ & $5.3\%_{\pm0.4}$ & $18.9\%_{\pm0.3}$ & - \\  \hline
\end{tabular}
\end{table}

\section{Acknowledgments}

FS thanks Junlin Zhang and Hui Zhang for discussions on the project.

\clearpage
\newpage
\bibliographystyle{assets/plainnat}
\bibliography{scu}

@misc{bai2025qwen3vltechnicalreport,
      title={Qwen3-VL Technical Report}, 
      author={Shuai Bai and Yuxuan Cai and Ruizhe Chen and Keqin Chen and Xionghui Chen and Zesen Cheng and Lianghao Deng and Wei Ding and Chang Gao and Chunjiang Ge and Wenbin Ge and Zhifang Guo and Qidong Huang and Jie Huang and Fei Huang and Binyuan Hui and Shutong Jiang and Zhaohai Li and Mingsheng Li and Mei Li and Kaixin Li and Zicheng Lin and Junyang Lin and Xuejing Liu and Jiawei Liu and Chenglong Liu and Yang Liu and Dayiheng Liu and Shixuan Liu and Dunjie Lu and Ruilin Luo and Chenxu Lv and Rui Men and Lingchen Meng and Xuancheng Ren and Xingzhang Ren and Sibo Song and Yuchong Sun and Jun Tang and Jianhong Tu and Jianqiang Wan and Peng Wang and Pengfei Wang and Qiuyue Wang and Yuxuan Wang and Tianbao Xie and Yiheng Xu and Haiyang Xu and Jin Xu and Zhibo Yang and Mingkun Yang and Jianxin Yang and An Yang and Bowen Yu and Fei Zhang and Hang Zhang and Xi Zhang and Bo Zheng and Humen Zhong and Jingren Zhou and Fan Zhou and Jing Zhou and Yuanzhi Zhu and Ke Zhu},
      year={2025},
      eprint={2511.21631},
      archivePrefix={arXiv},
      primaryClass={cs.CV},
      url={https://arxiv.org/abs/2511.21631}, 
}

@article{jiang2026embed,
  title={Embed-rl: Reinforcement learning for reasoning-driven multimodal embeddings},
  author={Jiang, Haonan and Wang, Yuji and Zhu, Yongjie and Lu, Xin and Qin, Wenyu and Wang, Meng and Wan, Pengfei and Tang, Yansong},
  journal={arXiv preprint arXiv:2602.13823},
  year={2026}
}

@misc{li2026qwen3vlembeddingqwen3vlrerankerunifiedframework,
      title={Qwen3-VL-Embedding and Qwen3-VL-Reranker: A Unified Framework for State-of-the-Art Multimodal Retrieval and Ranking}, 
      author={Mingxin Li and Yanzhao Zhang and Dingkun Long and Keqin Chen and Sibo Song and Shuai Bai and Zhibo Yang and Pengjun Xie and An Yang and Dayiheng Liu and Jingren Zhou and Junyang Lin},
      year={2026},
      eprint={2601.04720},
      archivePrefix={arXiv},
      primaryClass={cs.CL},
      url={https://arxiv.org/abs/2601.04720}, 
}

@inproceedings{wu2023exploring,
  title={Exploring video quality assessment on user generated contents from aesthetic and technical perspectives},
  author={Wu, Haoning and Zhang, Erli and Liao, Liang and Chen, Chaofeng and Hou, Jingwen and Wang, Annan and Sun, Wenxiu and Yan, Qiong and Lin, Weisi},
  booktitle={2023 IEEE/CVF International Conference on Computer Vision (ICCV)},
  pages={20087--20097},
  year={2023},
  organization={IEEE}
}

@inproceedings{yuan2023where,
  author    = {Yuan, Zheng and Yuan, Fajie and Song, Yu and Ni, Yongxin and Yu, Zhankui and Liu, Yu and Tan, Jianjun},
  title     = {Where to Go Next for Recommender Systems? ID- vs. Modality-based Recommender Models Revisited},
  booktitle = {Proceedings of the 46th International ACM SIGIR Conference on Research and Development in Information Retrieval},
  series    = {SIGIR '23},
  year      = {2023},
  isbn      = {9781450394086},
  location  = {Taipei, Taiwan},
  pages     = {2639--2649},
  url       = {https://doi.org/10.1145/3539618.3591932},
  doi       = {10.1145/3539618.3591932},
  publisher = {Association for Computing Machinery},
  address   = {New York, NY, USA}
}

@inproceedings{li2025exploring,
  author    = {Li, Ruyu and Deng, Wenhao and Cheng, Yu and Yuan, Zheng and Zhang, Jiaqi and Yuan, Fajie},
  title     = {Exploring the Upper Limits of Text-Based Collaborative Filtering Using Large Language Models: Discoveries and Insights},
  booktitle = {Proceedings of the 34th ACM International Conference on Information and Knowledge Management (CIKM '25)},
  year      = {2025},
  location  = {Seoul, Republic of Korea},
  publisher = {Association for Computing Machinery},
  doi       = {10.1145/3746252.3761429}
}

@inproceedings{fu2024exploring,
  title={Exploring Adapter-based Transfer Learning for Recommender Systems: Empirical Studies and Practical Insights},
  author={Fu, Junchen and Yuan, Fajie and Song, Yu and Yuan, Zheng and Cheng, Mingyue and Cheng, Shenghui and Zhang, Jiaqi and Wang, Jie and Pan, Yunzhu},
  booktitle={Proceedings of the 17th ACM International Conference on Web Search and Data Mining (WSDM '24)},
  year={2024},
  url={https://arxiv.org/abs/2305.15036}
}

@inproceedings{cheng2024image,
  author    = {Cheng, Yu and Pan, Yunzhu and Zhang, Jiaqi and Ni, Yongxin Trick and Sun, Aixin and Yuan, Fajie},
  title     = {An Image Dataset for Benchmarking Recommender Systems with Raw Pixels},
  booktitle = {Proceedings of the 2024 SIAM International Conference on Data Mining (SDM)},
  pages     = {418--426},
  year      = {2024},
  doi       = {10.1137/1.9781611978032.49},
}

@inproceedings{rajput2023recommender,
  title={Recommender Systems with Generative Retrieval},
  author={Rajput, Shashank and Mehta, Nikhil and Singh, Anima and Keshavan, Raghunandan H. and Vu, Trung and Heldt, Lukasz and Hong, Lichan and Tay, Yi and Tran, Vinh Q. and Samost, Jonah and Kula, Maciej and Chi, Ed H. and Sathiamoorthy, Maheswaran},
  booktitle={Advances in Neural Information Processing Systems (NeurIPS)},
  volume={36},
  year={2023}
}

@inproceedings{ju2025generative,
  title     = {Generative Recommendation with Semantic IDs: A Practitioner's Handbook},
  author    = {Ju, Clark Mingxuan and Collins, Liam and Neves, Leonardo and Kumar, Bhuvesh and Wang, Louis Yufeng and Zhao, Tong and Shah, Neil},
  booktitle = {Proceedings of the 34th ACM International Conference on Information and Knowledge Management (CIKM)},
  year      = {2025}
}

@inproceedings{liu2024alignrec,
  title={AlignRec: Aligning and Training in Multimodal Recommendations},
  author={Liu, Yifan and Zhang, Kangning and others},
  booktitle={Proceedings of the 33rd ACM International Conference on Information and Knowledge Management},
  pages={1504--1513},
  year={2024},
  url={https://dl.acm.org/doi/10.1145/3627673.3679626}
}

@inproceedings{covington2016deep,
  author    = {Covington, Paul and Adams, Jay and Sargin, Emre},
  title     = {Deep Neural Networks for YouTube Recommendations},
  booktitle = {Proceedings of the 10th ACM Conference on Recommender Systems},
  series    = {RecSys '16},
  year      = {2016},
  pages     = {191--198},
  publisher = {Association for Computing Machinery},
  address   = {New York, NY, USA},
  doi       = {10.1145/2959100.2959190},
  url       = {https://doi.org}
}

@article{deng2025onerec,
  title={OneRec: Unifying Retrieve and Rank with Generative Recommender and Iterative Preference Alignment},
  author={Deng, Jiaxin and Wang, Shiyao and Cai, Kuo and Ren, Lejian and Hu, Qigen and Ding, Weifeng and Luo, Qiang and Zhou, Guorui},
  journal={arXiv preprint arXiv:2502.18965},
  year={2025}
}

@inproceedings{sun2025engagement,
  title={Engagement Prediction of Short Videos with Large Multimodal Models},
  author={Sun, Wei and Cao, Linhan and Cao, Yuqin and Zhang, Weixia and Wen, Wen and Zhang, Kaiwei and Chen, Zijian and Lu, Fangfang and Min, Xiongkuo and Zhai, Guangtao},
  booktitle={Proceedings of the IEEE/CVF International Conference on Computer Vision (ICCV) Workshops},
  year={2025}
}

@misc{li2025vquala2025challengeengagement,
      title={VQualA 2025 Challenge on Engagement Prediction for Short Videos: Methods and Results}, 
      author={Dasong Li and Sizhuo Ma and Hang Hua and Wenjie Li and Jian Wang and Chris Wei Zhou and Fengbin Guan and Xin Li and Zihao Yu and Yiting Lu and Ru-Ling Liao and Yan Ye and Zhibo Chen and Wei Sun and Linhan Cao and Yuqin Cao and Weixia Zhang and Wen Wen and Kaiwei Zhang and Zijian Chen and Fangfang Lu and Xiongkuo Min and Guangtao Zhai and Erjia Xiao and Lingfeng Zhang and Zhenjie Su and Hao Cheng and Yu Liu and Renjing Xu and Long Chen and Xiaoshuai Hao and Zhenpeng Zeng and Jianqin Wu and Xuxu Wang and Qian Yu and Bo Hu and Weiwei Wang and Pinxin Liu and Yunlong Tang and Luchuan Song and Jinxi He and Jiaru Wu and Hanjia Lyu},
      year={2025},
      eprint={2509.02969},
      archivePrefix={arXiv},
      primaryClass={cs.CV},
      url={https://arxiv.org/abs/2509.02969}, 
}

@inproceedings{kayal-etal-2025-large,
    title = "Large Language Models Are Natural Video Popularity Predictors",
    author = "Kayal, Pratik and Mettes, Pascal and Dehmamy, Nima and Park, Minsu",
    editor = "Che, Wanxiang and Nabende, Joyce and Shutova, Ekaterina and Pilehvar, Mohammad Taher",
    booktitle = "Findings of the Association for Computational Linguistics: ACL 2025",
    month = jul,
    year = "2025",
    address = "Vienna, Austria",
    publisher = "Association for Computational Linguistics",
    url = "https://aclanthology.org/2025.findings-acl.597/",
    doi = "10.18653/v1/2025.findings-acl.597",
    pages = "11432--11464"
}

@misc{xu2025smtpdnewbenchmarktemporal,
      title={SMTPD: A New Benchmark for Temporal Prediction of Social Media Popularity}, 
      author={Yijie Xu and Bolun Zheng and Wei Zhu and Hangjia Pan and Yuchen Yao and Ning Xu and Anan Liu and Quan Zhang and Chenggang Yan},
      year={2025},
      eprint={2503.04446},
      archivePrefix={arXiv},
      primaryClass={cs.SI},
      url={https://arxiv.org/abs/2503.04446},
}

@inproceedings{li2024delving,
  title={Delving Deep into Engagement Prediction of Short Videos},
  author={Li, Dasong and Li, Wenjie and Lu, Baili and Li, Hongsheng and Ma, Sizhuo and Krishnan, Gurunandan and Wang, Jian},
  booktitle={European Conference on Computer Vision (ECCV)},
  year={2024}
}

@article{Song2025LargeLM,
  title   = {Large Language Models for Subjective Language Understanding: A Survey},
  author  = {Changhao Song and Yazhou Zhang and Hui Gao and Ben Yao and Peng Zhang},
  journal = {arXiv preprint arXiv:2508.07959},
  year    = {2025},
  url     = {https://arxiv.org/abs/2508.07959}
}

@inproceedings{das2024decoder,
  title={A decoder-only foundation model for time-series forecasting},
  author={Das, Abhimanyu and Kong, Weihao and Sen, Rajat and Zhou, Yichen},
  booktitle={Proceedings of the 41st International Conference on Machine Learning},
  pages={10020--10037},
  year={2024},
  volume={235},
  series={Proceedings of Machine Learning Research},
  publisher={PMLR},
  url={https://proceedings.mlr.press/v235/das24c.html}
}

\clearpage
\newpage
\beginappendix

\section{Additional Details on Experiments}
\label{appModelTrainingDetails}

\paragraph{LER Training Details} The prediction head is an MLP with
hidden sizes $[1024,1024,512]$, trained with AdamW at a learning rate of $10^{-4}$ and batch size 4096 for up to 100 epochs with early stopping (patience 20). The end-to-end runs LoRA-adapt the Qwen3-VL backbone ($r{=}128,\alpha{=}128$) with the visual tower held frozen. Video is decoded to four uniformly sampled frames, with per-frame pixels bounded to $[16{,}384,\, 1{,}048{,}576]$ and patch size 16. The text stream concatenates the post body, OCR, and ASR transcripts under a fixed instruction template (``Represent the user's input.''). All embeddings are L2-normalized. Target rates are power-transformed with exponent $0.5$ and inverted at evaluation. Training used 32  A100.

\paragraph{EIT Training Details} All trajectory models are trained with AdamW (learning rate $10^{-4}$, weight decay $10^{-4}$, gradient-norm clipping at $1.0$) over batches of 512 items ($\times 7$ signals per item), up to
$5000$ steps. The causal transformer head has $d_{\text{model}}=512/1024$, 2/4/8 layers, eight heads, feed-forward multiplier four, and dropout $0.1$. The readout head is an MLP $[512] \to 7{\times}24$. For \timesfm, we used the official TimesFM 2.0 checkpoint~\footnote{https://huggingface.co/google/timesfm-2.0-500m-pytorch}. Content is injected by a hypernetwork that emits a per-item LoRA (rank $8$, scale $1$) on each decoder's $q,k,v,o$ projections through a
HyperFormer factorization: the content embedding is projected to a code (dim
$256$), passed through a shared trunk (width $512$), and specialized per target
by a learned embedding (dim $64$). 32  A100 were used for training.

\section{Additional Results on EIT}

Table~\ref{tTraj} reports aggregated MAE at different $k$ by various methods, complementary to Fig.~\ref{fTraj}.  \cb family models attain stronger performance in each category: without any content information, objective content understanding from frozen VLM model and subjective content understanding from fine-tuned VLM model. 

Since all models need to make autoregressive-style predictions, they all use subjective content understanding signals from view interaction statistics.  Conditioning on that, content information, either objective or subjective, is less important. 

\begin{figure}[h]
\centering
\includegraphics[width=0.75\columnwidth]{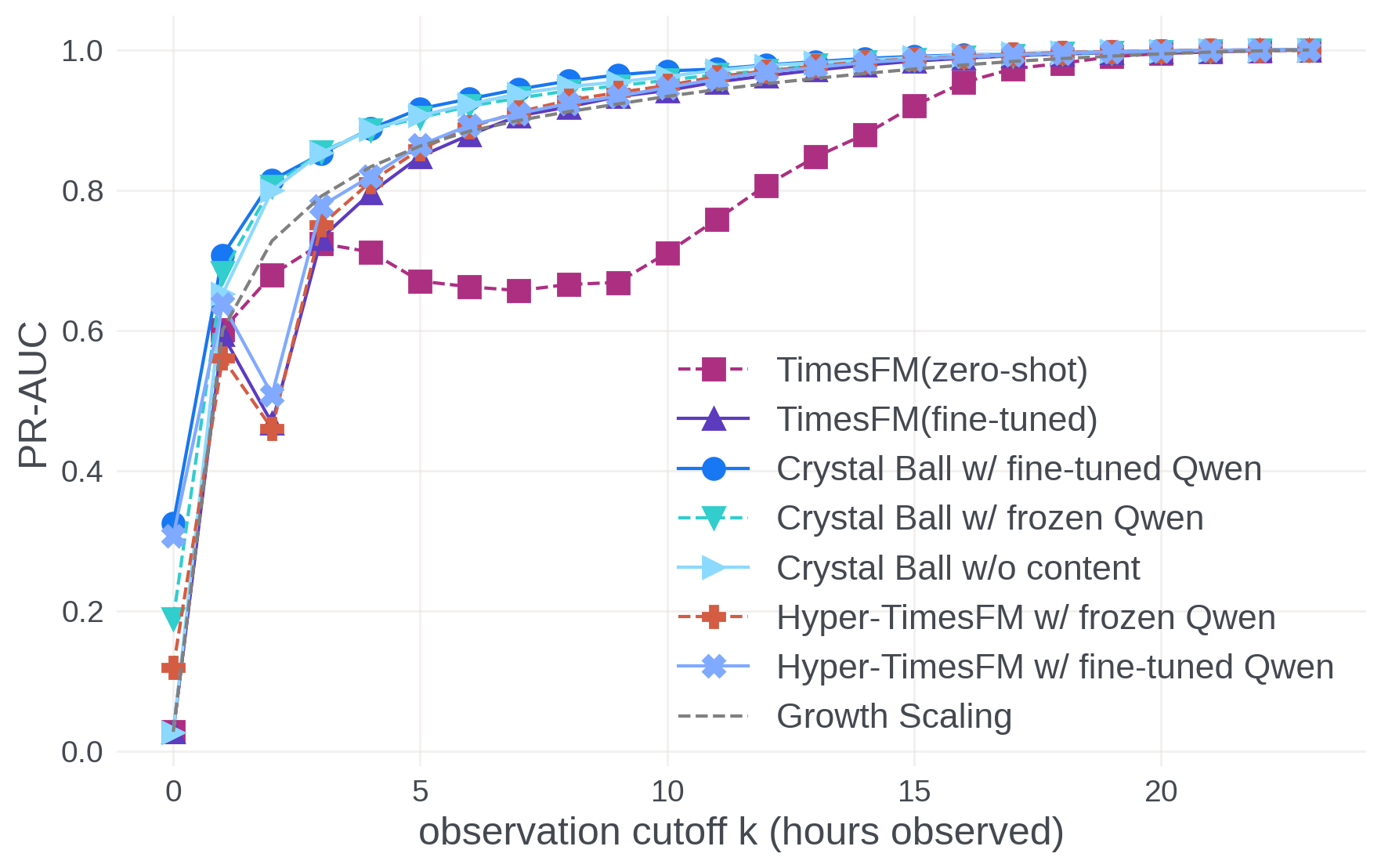}
\caption{Breakout (number of views exceeding a threshold $X,000$ at a given time $Y$ hours) Precision-Recall AUC versus observation cutoff k. The base rate of breakout is 2.77\%.}
\label{fBreakout}
\end{figure}

Fig.~\ref{fBreakout} displays the precision-recall AUC curves for various methods to detect whether a breakout is to happen at a given hour. The findings there are consistent with those in Fig.~\ref{fTraj} and Table~\ref{tTraj}.


\begin{table}[t]
\centering
\caption{Results of Engagement Intensity Trajectory (EIT) on \textbf{\dsTraj{}}:
Reported are MAE (Mean Absolute Error, lower is better) with 95\% confidence
intervals, grouped by how content is injected.}
\label{tTraj}
\begin{tabular}{@{}l c@{}}
\toprule
\textbf{Model} & \textbf{MAE} \\
\midrule
\multicolumn{2}{@{}l}{\textit{Baseline: no content embedding;}}\\
\multicolumn{2}{@{}l}{\textit{subjective content knowledge from observed engagements only}} \\
\quad \texttt{Mean-trajectory}    & $2.4298 \pm 0.0031$ \\
\quad \texttt{Persistence}        & $0.4134 \pm 0.0007$ \\
\quad \elasticshape               & $0.3607 \pm 0.0005$ \\
\quad \timesfmno                  & $0.4283 \pm 0.0011$ \\
\quad \timesfmft                  & $0.2680 \pm 0.0007$ \\
\quad \cbno                       & $0.2128 \pm 0.0006$ \\
\midrule
\multicolumn{2}{@{}l}{\textit{Content from frozen VLM model;}} \\
\multicolumn{2}{@{}l}{\textit{subjective content knowledge from observed engagements}} \\
\quad \timesfmcont{frozen Qwen-2B}       & $0.2595 \pm 0.0006$ \\
\quad \texttt{GRU w/ frozen Qwen-2B}     & $0.1995 \pm 0.0006$ \\
\quad \cbcont{frozen Qwen-2B}            & $0.1901 \pm 0.0005$ \\
\midrule
\multicolumn{2}{@{}l}{\textit{Subjective content knowledge}}\\
\multicolumn{2}{@{}l}{\textit{from fine-tuned VLM and observed engagements}} \\
\quad \timesfmcont{fine-tuned Qwen-2B}   & $0.2447 \pm 0.0006$ \\
\quad \cbcont{fine-tuned Qwen-2B}        & $0.1818 \pm 0.0005$ \\
\bottomrule
\end{tabular}
\end{table}

\end{document}